\documentclass{article}

\usepackage{microtype}
\usepackage{graphicx}
\usepackage{booktabs} 
\usepackage{capt-of}

\usepackage{amsmath}
\usepackage{amssymb}

\usepackage[hypertexnames=false]{hyperref}

\usepackage{placeins}

\usepackage[accepted]{mlsys2025}

\makeatletter
\renewcommand{\Notice@String}{Preprint.}
\makeatother

\mlsystitlerunning{\fontsize{8}{9}\selectfont\fontfamily{lmr}\fontseries{b}\selectfont FlowMatch-Parallel: Low-Latency Multi-GPU Temporal Parallelism for Flow Matching Inference}

\begin{document}

\twocolumn[
\mlsystitle{FlowMatch-Parallel: Low-Latency Multi-GPU Temporal Parallelism for Flow Matching Inference}

\begin{mlsysauthorlist}
\mlsysauthor{Hongjin Lin}{uestc}\unskip,\ 
\mlsysauthor{Kexin Chen}{zuel}\unskip,\ 
\mlsysauthor{Zhiyong Wang}{uestc}
\end{mlsysauthorlist}

\mlsysaffiliation{uestc}{University of Electronic Science and Technology of China}
\mlsysaffiliation{zuel}{Zhongnan University of Economics and Law}

\mlsyscorrespondingauthor{Zhiyong Wang}{zhywang@uestc.edu.cn}

\hypersetup{%
  pdftitle={FlowMatch-Parallel: Low-Latency Multi-GPU Temporal Parallelism for Flow Matching Inference},
  pdfauthor={Hongjin Lin; Kexin Chen; Zhiyong Wang},
  pdfsubject={Preprint}
}

\vskip 0.3in

\begin{abstract}
Flow Matching (FM) inference uses only a few dozen sampling steps, yet sequential state dependencies still constrain single-job latency. We find that Classical Parareal scales poorly in this low-step regime because cross-partition boundary propagation exposes substantial GPU waiting, while FM trajectories exhibit pronounced temporal heterogeneity in numerical sensitivity, with interval rankings that remain stable across sampled inputs. We present \textbf{FlowMatch-Parallel}, which combines an online \textbf{Exactness-Gated Parareal Pipeline (EGPP)} with a \textbf{Flow-Aware Offline Planner}. EGPP uses \textbf{Dependency-Ready Propagation} and \textbf{Exactness-Gated Skipping and Retirement} to shorten the dependency-critical execution path without changing the Parareal update. The Planner applies \textbf{Heterogeneous Solver Assignment (HSA)} and \textbf{Partition Rebalancing (PR)} to reduce and rebalance fine-solver work, selecting cached plans through risk screening and endpoint verification. On eight GPUs, the complete EGPP+HSA+PR configuration (Full) achieves \textbf{$2.45\times$--$2.61\times$} speedup across four 24-step CFM workloads and \textbf{$3.19\times$} on 32-step SD3.5 Large. EGPP reduces eight-GPU dependency stall from \textbf{40.04\% to 0.41\%}. Across CFM workloads, paired endpoint errors remain small; CFM FID and SD3.5 FID/CLIP evaluations further characterize generation quality alongside the measured speedups.

\end{abstract}
]

\printAffiliationsAndNotice{}

\section{Introduction}
\label{sec:introduction}

Flow Matching (FM) underlies modern image generators, including the Stable Diffusion 3 family~\cite{esser2024sd3}. Despite requiring only a few dozen sampling steps, inference advances through a sequence of velocity-field evaluations: the next state cannot be computed until the current state is available. This sampling-time dependency remains a critical latency bottleneck for a single generation job.

Distributed generative inference commonly parallelizes model layers, spatial or sequence dimensions, batches, or independent requests~\cite{li2024distrifusion,chen2024asyncdiff,fang2025pipefusion,yang2025scalefusion,chen2026dbsp,ahmad2025diffserve,feng2026streamdiffusionv2}. These approaches can reduce per-job latency or improve throughput, but they do not remove the sequential dependence between sampling steps. \textbf{Intra-job temporal parallelism} directly targets per-job sampling latency and complements throughput-oriented parallelism, particularly under limited request concurrency.

Classical Parareal~\cite{lions2001parareal} exposes temporal concurrency by performing fine propagation on separate time partitions and sequentially correcting their boundaries using a cheaper coarse solver. Parareal-style refinement has also been explored for diffusion sampling~\cite{selvam2024selfrefining}. Yet low-step FM leaves little work in each partition to amortize dependency propagation. On 24-step CIFAR10, Classical Parareal achieves only \textbf{0.66$\times$, 0.92$\times$, and 1.32$\times$} speedup with 2, 4, and 8 GPUs; dependency stall increases from \textbf{11.0\% to 40.0\%}. Thus, parallel fine solves alone do not translate into effective online sampling scaling.

We identify a second opportunity: the effect of local numerical coarsening on the final endpoint varies substantially across temporal locations, but the intervals' sensitivity ranking remains consistent across inputs. Measurements on CFM/CIFAR10, CFM/ImageNet64, and SD3.5/COCO2014 suggest that uniformly assigning the same fine solver and temporal width to every partition incurs avoidable work and load imbalance.

\textbf{FlowMatch-Parallel} addresses both challenges. Its online \textbf{Exactness-Gated Parareal Pipeline (EGPP)} initiates work when dependencies become ready, forwards corrected boundaries without iteration-level barriers, and exploits partition exactness to skip unnecessary coarse corrections and retire completed partitions. Its offline \textbf{Flow-Aware Planner} uses \textbf{Heterogeneous Solver Assignment (HSA)} to choose lower-cost solvers in less sensitive regions and \textbf{Partition Rebalancing (PR)} to redistribute the remaining work. Risk screening and endpoint verification select a static plan, cached before deployment so profiling and search do not enter online latency.

Across four CFM workloads, Full achieves \textbf{2.45$\times$--2.61$\times$} speedup at 24 steps/8 GPUs; CIFAR10 reaches \textbf{3.13$\times$} at 32 steps/8 GPUs, and SD3.5 Large reaches \textbf{3.19$\times$} at 32 steps/8 GPUs. Ablations show that EGPP reduces eight-GPU dependency stall from \textbf{40.04\% to 0.41\%}, while HSA and PR deliver their strongest gains jointly. Quality, scaling, planner-overhead, and serving experiments quantify numerical fidelity, explain the scaling gains, and identify favorable deployment regimes.

Our contributions are: (i) characterization of dependency-critical waiting and stable temporal numerical heterogeneity in low-step FM; (ii) \textbf{EGPP}, combining dependency-ready execution with exactness-gated skipping and retirement while preserving Parareal semantics; (iii) a \textbf{Flow-Aware Offline Planner}, combining HSA, PR, risk screening, and endpoint verification to cache reusable plans; and (iv) multi-model evidence of online sampling speedup, mechanism effectiveness, scalability, numerical fidelity, deployment overhead, and serving behavior.

\section{Background and Motivation}
\label{sec:background}

\subsection{Serial FM and Classical Parareal}
\label{sec:serial-fm}

FM learns a velocity field for the ODE \(dx/dt=v_\theta(x,t)\), with \(x(0)=x_0\sim\mathcal N(0,I)\). Numerical integration advances sequentially as \(x_{i+1}=\mathcal S(x_i,t_i,t_{i+1})\) over \(N\) steps. Batching parallelizes evaluations across samples, not successive temporal states. We use \textbf{Euler} as the coarse solver and consider \textbf{AB2} (one velocity evaluation per interval) and \textbf{Midpoint} (two evaluations) as fine solvers; their normalized fine-step costs are 1 and 2, respectively.

Classical Parareal~\cite{lions2001parareal} divides the trajectory into \(M\) partitions. With fine propagator \(\mathcal F_i\), coarse propagator \(\mathcal G_i\), and correction iteration \(p\), the update is

\begin{equation}
\label{eq:parareal}
x_{i+1}^{p+1}=\mathcal F_i(x_i^p)+\mathcal G_i(x_i^{p+1})-\mathcal G_i(x_i^p).
\end{equation}

Fine propagations can run concurrently, whereas \(\mathcal G_i(x_i^{p+1})\) depends on the newly corrected upstream boundary. Thus, parallelizing expensive fine evaluations does not remove the serial propagation of current-iteration boundary states. Parareal also has a \emph{prefix exactness} property: leading partitions progressively recover the serial fine solution, allowing subsequent computation on an exact partition to be eliminated. EGPP exploits both properties without changing Eq.~\eqref{eq:parareal}. The exactness property applies to the leading prefix as correction iterations advance.

\subsection{Observation 1: Dependency Propagation Bottleneck}
\label{sec:motivation-bottleneck}

We isolate temporal-execution costs on CIFAR10 with 24 steps, image batch \(B=1\), exact mode \(\tau=0\), and 2/4/8 GPUs. This experiment measures execution behavior independently of tolerance-based early stopping.

\begin{figure}[!t]
\centering
\includegraphics[width=\columnwidth]{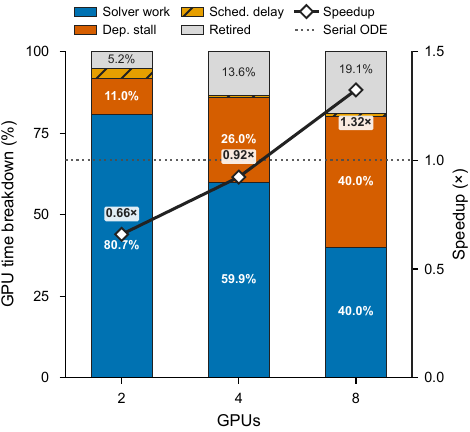}
\caption{\textbf{Classical Parareal bottleneck in low-step FM.} CIFAR10, 24 steps, \(B=1\), exact mode (\(\tau=0\)). Speedup is relative to single-GPU Serial Midpoint; stacked GPU-time categories distinguish solver work, dependency stall, scheduler delay, and retired capacity.}
\label{fig:classical-bottleneck}
\end{figure}

Fig.~\ref{fig:classical-bottleneck} shows speedups of only \textbf{0.66$\times$, 0.92$\times$, and 1.32$\times$} on 2, 4, and 8 GPUs. The solver-work fraction drops from \textbf{80.7\%} to \textbf{59.9\%} and \textbf{40.0\%}, while dependency stall grows from \textbf{11.0\%} to \textbf{26.0\%} and \textbf{40.0\%}; scheduler delay remains small. With shorter partitions, boundary waiting consumes increasingly more GPU capacity. Improving low-step temporal parallelism therefore requires \emph{dependency-ready boundary propagation}, not merely additional fine-solver parallelism. A larger GPU count increases the number of boundaries that each correction must traverse, while simultaneously reducing useful fine work per partition. The experiment isolates \emph{dependency stall} (waiting for an unavailable boundary) from \emph{scheduler delay} (waiting despite satisfied dependencies), identifying boundary propagation as EGPP's primary optimization target. The accounting definitions are detailed in Appendix~\ref{app:measurement}.

\subsection{Observation 2: Temporal Numerical Heterogeneity}
\label{sec:temporal-heterogeneity}

We characterize the sensitivity of the final endpoint to coarsening a single temporal interval. Let \(x_{T,k}^{\mathrm{ref}}\) be the reference endpoint of input \(k\), and \(x_{T,k}^{(i)}\) the endpoint when only interval \(i\) is coarsened. Define

\begin{equation}
\label{eq:sensitivity}
S[k,i]=\frac{\|x_{T,k}^{(i)}-x_{T,k}^{\mathrm{ref}}\|_2}{\max\bigl(\|x_{T,k}^{\mathrm{ref}}\|_2,\varepsilon\bigr)}.
\end{equation}

The 24-interval controlled-coarsening experiment uses two Midpoint half-steps per reference interval and replaces only the tested interval by one full Midpoint step; all other intervals remain unchanged. We summarize heterogeneity by \(H[k]=Q_{90,i}(S[k,i])/(Q_{10,i}(S[k,i])+\varepsilon)\) and cross-input ranking stability by Spearman correlation \(C[k]\) against a leave-one-out aggregate sensitivity ranking. CFM/CIFAR10 and CFM/ImageNet64 each use 100 trajectories; SD3.5/COCO2014 uses 16.

\begin{figure*}[!t]
\centering
\includegraphics[width=\textwidth]{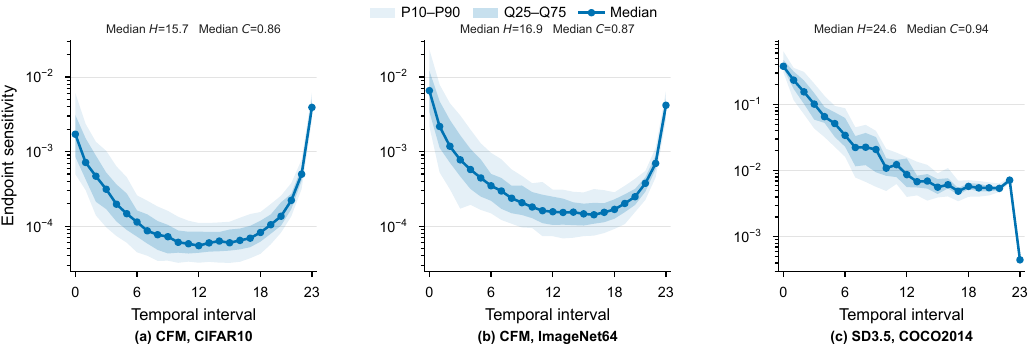}
\caption{\textbf{Temporal numerical heterogeneity in FM.} Controlled-coarsening endpoint sensitivity on CFM/CIFAR10, CFM/ImageNet64, and SD3.5 Large/COCO2014; median, interquartile, and P10--P90 ranges show strong temporal variation with stable cross-input ordering.}
\label{fig:temporal-heterogeneity}
\end{figure*}

As shown in Fig.~\ref{fig:temporal-heterogeneity}, median \(H\) is \textbf{15.7, 16.9, and 24.6}, and median \(C\) is \textbf{0.86, 0.87, and 0.94} for the three workloads. These observations motivate reusable, non-uniform solver allocation. \textbf{Controlled-coarsening sensitivity \(S[k,i]\) characterizes temporal heterogeneity}, while the deployed Planner estimates a lightweight surrogate \(d_{k,i}/D_i\) from representative trajectories (Section~\ref{sec:planner}).

\section{System Design}
\label{sec:system-design}

\subsection{Overview}
\label{sec:overview}

\begin{figure*}[!t]
\centering
\includegraphics[width=\textwidth]{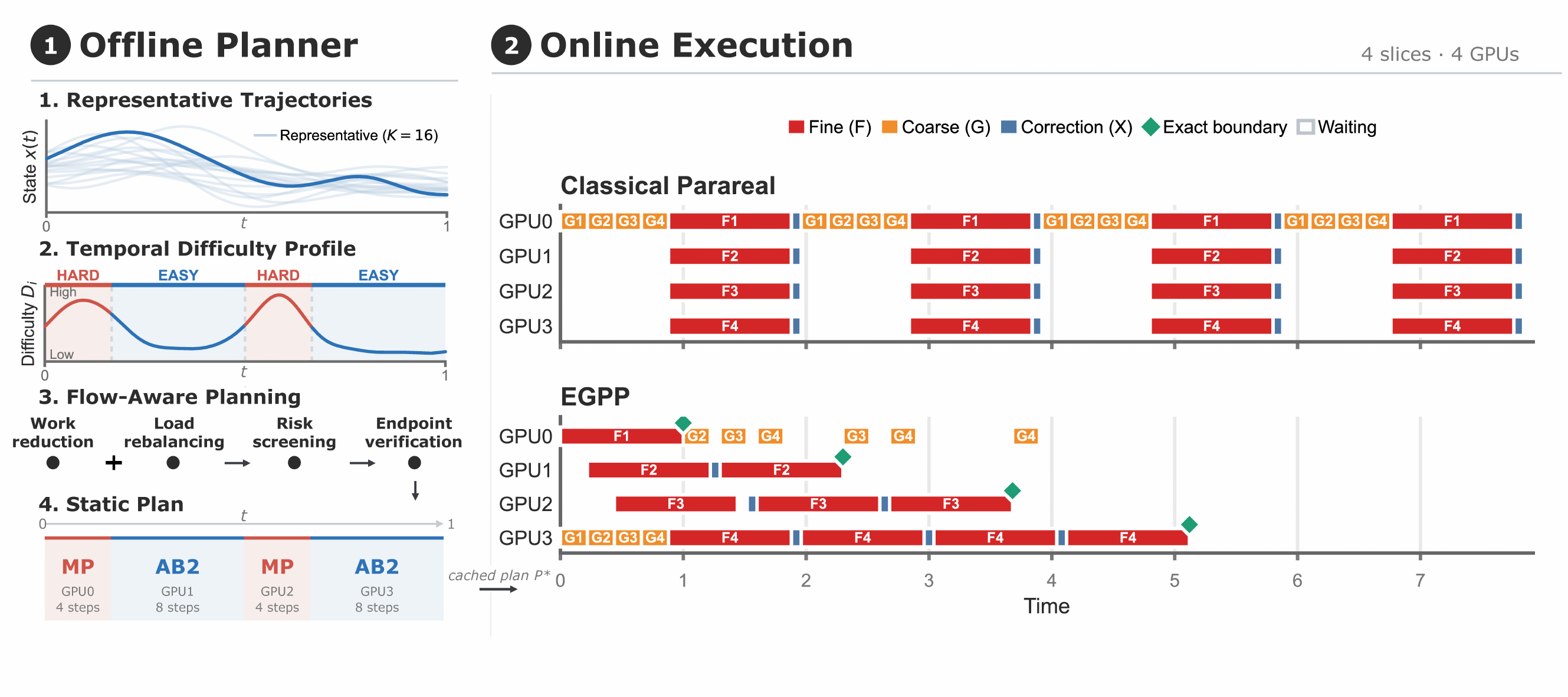}
\caption{\textbf{FlowMatch-Parallel overview.} Offline profiling produces a temporal difficulty surrogate; HSA reduces work, PR rebalances remaining work, and risk screening plus endpoint verification select cached \(P^\star\). Online EGPP shortens the Classical Parareal dependency-critical path through dependency-ready propagation and exactness-gated skipping/retirement. The solver pattern and partition widths illustrate the planning mechanism.}
\label{fig:system-overview}
\end{figure*}

FlowMatch-Parallel partitions the sampling-time dimension of one generation job across \(M\) GPUs, while each device retains the full model and processes the complete image batch. Fig.~\ref{fig:system-overview} separates \textbf{offline workload planning} from \textbf{online temporal execution}. For fixed model/data configuration, sampling length \(N\), and GPU count \(M\), the Planner constructs a plan \(P^\star=(s_1,\ldots,s_M;T_0,\ldots,T_M)\), encoding each partition's fine solver and temporal boundaries, and checks its endpoint error on the hardest profiling trajectories rather than on a held-out set. EGPP executes the temporal dependency graph using the cached plan, separating online scheduling from offline plan construction.

The Planner determines \textbf{what} and \textbf{how much} each partition computes; EGPP determines \textbf{when} those tasks can run. This division targets both numerical workload and the dependency-critical execution path.

\subsection{Exactness-Gated Parareal Pipeline}
\label{sec:egpp}

EGPP maintains the Parareal correction in Eq.~\eqref{eq:parareal} but, building on event-driven Parareal scheduling~\cite{berry2012event}, replaces iteration-sized synchronized progress with a static, dependency-driven task schedule. For partition \(i\), the fine term \(\mathcal F_i(x_i^p)\) and old coarse term \(\mathcal G_i(x_i^p)\) depend only on the previous-iteration input. They can be computed and cached before the current-iteration boundary arrives. By contrast, the new coarse term \(\mathcal G_i(x_i^{p+1})\) waits for \(x_i^{p+1}\) from partition \(i-1\), so receiving that boundary, executing the new coarse term and correction, and forwarding \(x_{i+1}^{p+1}\) form the dependency-critical propagation path.

\subsubsection{Dependency-Ready Propagation}
\label{sec:egpp-dep}

EGPP schedules the fine and old-coarse computations as soon as \(x_i^p\) becomes available. Upon arrival of \(x_i^{p+1}\), partition \(i\) immediately executes its new coarse term, combines it with the cached terms, and forwards the corrected boundary downstream. Tasks therefore wait only for their true upstream dependencies; \textbf{no iteration-level global barrier} separates successive corrections. In execution-graph terms, each partition has two readiness events: availability of the old state permits speculative local fine/old-coarse work, whereas arrival of the newly corrected state permits the propagation-critical new-coarse/correction work. EGPP retains these dependencies but removes waiting for unrelated tasks in the same iteration. Its scheduler does not change the order in which boundary corrections depend on upstream outputs or the algebra used to compute them. The online timeline in Fig.~\ref{fig:system-overview} contrasts this continuous boundary propagation with the waiting gaps in Classical Parareal.

\subsubsection{Exactness-Gated Skipping and Retirement}
\label{sec:egpp-design}

Parareal's prefix exactness provides a second optimization. If the input boundary becomes exact, then \(x_i^{p+1}=x_i^p\); the new and old coarse propagations are equal, and Eq.~\eqref{eq:parareal} simplifies to

\begin{equation}
\label{eq:exactness}
x_i^{p+1}=x_i^p\quad\Longrightarrow\quad x_{i+1}^{p+1}=\mathcal F_i(x_i^p).
\end{equation}

EGPP consequently uses a \textbf{fine-only fast path}, skipping coarse operations and correction that have no effect once the exactness frontier reaches a partition. After its exact output boundary is committed, the partition is \textbf{retired} and omitted from later iterations. Skipping reduces work at the exactness transition; retirement avoids repeated work thereafter. This shrinks the active task graph while preserving the Parareal update and its partition-level exactness semantics. Retirement is applied after an exact boundary has been committed, independently of global early stopping. This distinction matters in normal CFM execution, where a separate tolerance check may end the \textbf{whole job} before the correction cap. The two conditions play different roles: exactness controls which tasks are unnecessary; convergence controls whether further correction iterations are attempted. Section~\ref{sec:ablation} separately measures reductions in dependency stall and redundant evaluations.

\subsection{Flow-Aware Offline Planner}
\label{sec:planner}

EGPP optimizes execution dependencies; the Planner reduces the fine work to be scheduled and mitigates resulting stragglers. It profiles \(K=16\) representative Midpoint trajectories once per model/dataset/step configuration, caching states and velocity evaluations. Unlike Section~\ref{sec:temporal-heterogeneity}'s controlled-coarsening endpoint sensitivity, the deployment surrogate uses the velocity's second-order temporal change \(J_{k,i}\), the time-interval width \(\Delta_i\), and an AB2 truncation coefficient \(\alpha_i\):

\begin{equation}
\label{eq:surrogate}
d_{k,i}=\frac{\alpha_i\|J_{k,i}\|_2}{\Delta_i\|u_{k,i}\|_2+\varepsilon},\qquad D_i=Q_{90,k}\bigl(d_{k,i}\bigr).
\end{equation}

Here \(u_{k,i}=v_\theta(x_{k,i},t_i)\); \(D_i\) provides a relative difficulty ranking of temporal intervals for solver assignment. Uniform-grid CFM and the native non-uniform SD3.5 \(\sigma\)-schedule use different finite-difference/truncation coefficients, specified in Appendix~\ref{app:algorithmic}. The same profile is reusable for multiple GPU counts.

\subsubsection{Heterogeneous Solver Assignment and Partition Rebalancing}
\label{sec:hsa-pr}

\textbf{HSA} selects Midpoint for numerically sensitive regions and permits cheaper AB2 in easier regions. Their normalized fine costs are \(c_{\mathrm{MP}}=2\) and \(c_{\mathrm{AB2}}=1\). HSA thus determines \textbf{what each partition computes}, reducing the total fine workload. Unequal solver costs create an opportunity to rebalance partition widths and reduce stragglers.

\textbf{PR} chooses partition widths based on inverse solver cost. For candidate solver pattern \((s_1,\ldots,s_M)\), it constructs continuous target widths

\begin{equation}
\label{eq:pr}
\widetilde w_j=N\frac{1/c_{s_j}}{\sum_{\ell=1}^{M}1/c_{s_\ell}},\qquad j=1,\ldots,M.
\end{equation}

The resulting widths are converted to positive integers by floor-plus-largest-remainder rounding while preserving the total of \(N\) intervals. With AB2:Midpoint step costs of 1:2, their ideal temporal-width ratio is 2:1. Unlike equal-width temporal partitions, this allocation reduces the likelihood that Midpoint-assigned GPUs dominate the fine-solver critical path; the solver pattern still determines which time locations receive each solver. PR determines \textbf{how much each partition computes} and rebalances the remaining fine work, approximated by \(W_j=w_jc_{s_j}\). HSA and PR thus address complementary bottlenecks: reducing total fine work and balancing the maximum per-GPU workload.

\begin{figure*}[!t]
\centering
\includegraphics[width=\textwidth]{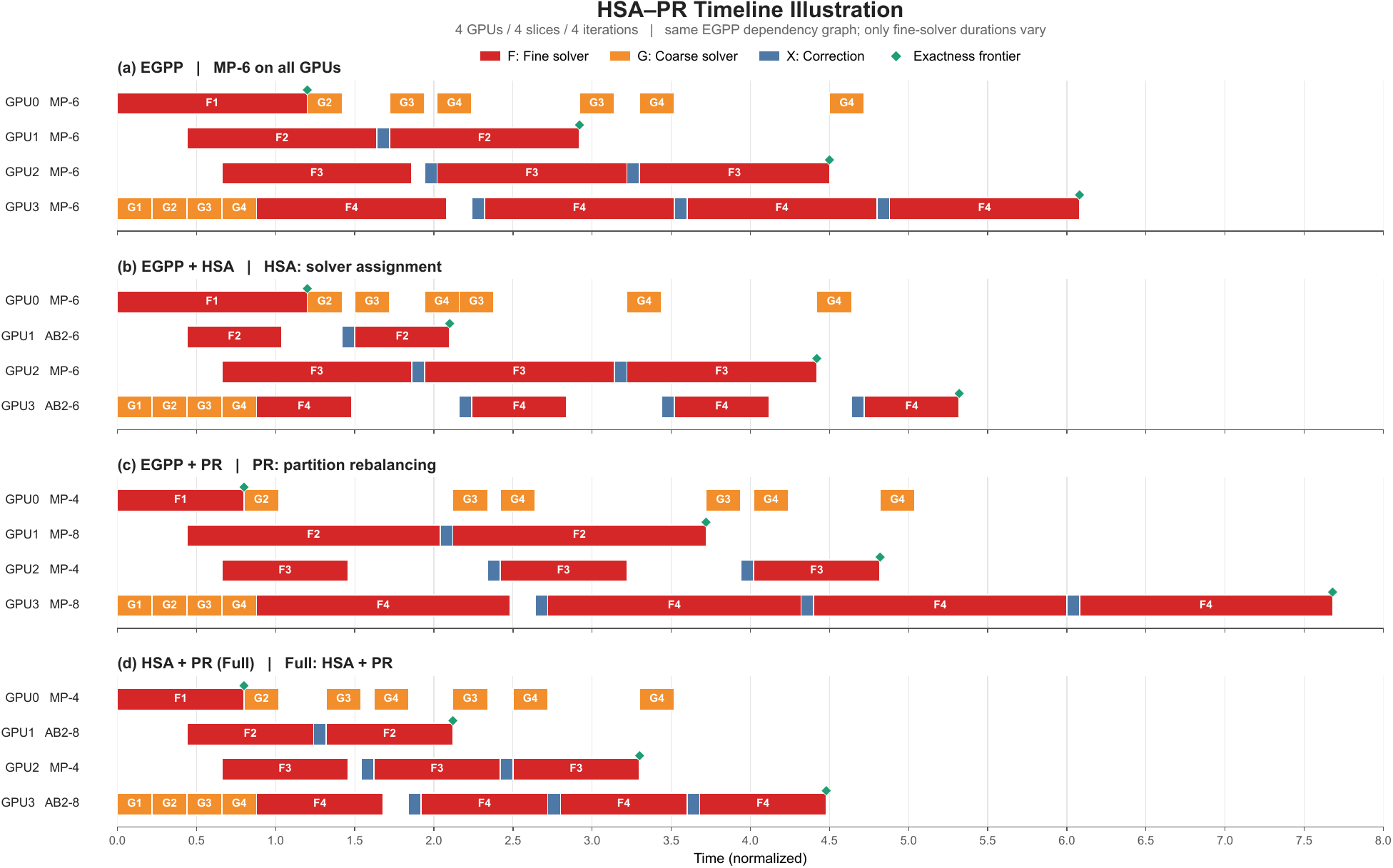}
\caption{\textbf{Illustrative EGPP/HSA/PR timelines.} Four-GPU, four-partition, four-iteration schematic under a common EGPP dependency graph: (a) EGPP, (b) EGPP+HSA, (c) EGPP+PR, and (d) Full. HSA changes fine-solver costs; PR changes partition widths. The schematic uses normalized time and four correction iterations to illustrate mechanism-level scheduling; the main-performance experiments use \(R_{\max}=2\). The PR-only panel uses manually chosen widths (4/8/4/8) with Midpoint on all GPUs to illustrate nonuniform partitioning; it is not an Eq. (5) output or a measured ablation.}
\label{fig:hsa-pr}
\end{figure*}

Fig.~\ref{fig:hsa-pr} makes their interaction explicit: HSA alone reduces total work but may leave an expensive partition on the critical path; PR alone redistributes work without the same solver-cost reduction. Their combination reduces fine work \emph{and} its maximum per-GPU allocation. Section~\ref{sec:ablation} tests this hypothesis quantitatively.

\subsubsection{Risk Screening and Endpoint Verification}
\label{sec:planner-selection}

For \(M\le8\), the Planner enumerates all \(2^M\) AB2/Midpoint patterns, applies PR, and evaluates each candidate's normalized fine cost and surrogate risk:

\begin{equation}
\label{eq:costrisk}
C(P)=\sum_{j=1}^{M}w_jc_{s_j},\qquad \bar R(P)=\frac{1}{N}\sum_{i\in\mathcal A(P)}D_i,
\end{equation}

where \(\mathcal A(P)\) is the set of AB2-assigned intervals. Risk screening uses \(\tau_J=\operatorname{median}(\bar R)+\lambda\operatorname{MAD}(\bar R)\), with \(\lambda=1.2\); the all-Midpoint plan is excluded from threshold estimation but retained as a fallback. Survivors are ordered by increasing \(C(P)\) and then increasing \(\bar R(P)\) within each cost group. At most the \textbf{Top-3 lowest-risk candidates per cost group} undergo endpoint verification.

To focus verification on difficult examples, each profiling trajectory receives \(\Gamma_k=\sum_i d_{k,i}\); the eight largest scores define the \textbf{hardest-8}. Candidate endpoints are compared with paired all-Midpoint reference endpoints, and final acceptance requires

\begin{equation}
\label{eq:verify}
\begin{aligned}
E(P)&=Q_{90,k\in\mathrm{hardest\text{-}8}\!}\left(
\frac{\|x_{T,k}^{P}-x_{T,k}^{\mathrm{MP}}\|_2}
{\|x_{T,k}^{\mathrm{MP}}\|_2+\varepsilon}\right)\\
&\le \epsilon_{\mathrm{val}}=0.05.
\end{aligned}
\end{equation}

The first candidate passing this profiling-set endpoint check in the \textbf{bounded, cost-first search} is cached as \(P^\star\); if no mixed-solver candidate passes, the all-Midpoint fallback is retained. The bounded procedure combines surrogate screening with empirical endpoint verification on selected trajectories; finite-iteration correction is evaluated separately. Appendix~\ref{app:algorithmic} provides the numerical construction, rounding, and search pseudocode.

\section{Implementation}
\label{sec:implementation}

\subsection{Online Runtime and Communication}
\label{sec:runtime}

FlowMatch-Parallel launches one process per participating GPU using \texttt{torchrun}, with one temporal partition per rank and a full model replica on every GPU. Each rank operates on the complete batch tensor; temporal boundary states and coarse outputs cross devices. After a serially propagated initial coarse chain establishes Parareal boundaries, EGPP executes a \textbf{pre-expanded static task graph} derived from \(P^\star\), avoiding a general-purpose dynamic scheduler. This is feasible because the number of time partitions is small and the chosen solver, interval boundaries, and inter-rank dependency topology are known at launch. Each rank advances along the local part of this graph and activates the appropriate fine/coarse/correction operation only when its input is ready. The runtime maps these readiness conditions to local task execution and asynchronous boundary forwarding.

Boundary states and coarse outputs are exchanged through \textbf{asynchronous NCCL point-to-point communication}; no full-state collective or iteration-level global barrier is needed. The receiver may perform independent local work while awaiting its upstream state. In particular, fine and old-coarse propagation can overlap the interval before the new boundary is received; the new coarse solve cannot. Communication carries correction dependencies without broadcasting complete states to every GPU. The exactness frontier activates fine-only paths and retires completed partitions from subsequent static schedules. When CFM tolerance-based convergence checking is enabled, only scalar errors are aggregated by \texttt{all\_reduce}. The initial noise batch follows a consistent seeded sequence across ranks. Serial references use single-GPU \texttt{torchdiffeq} Midpoint for CFM and the corresponding serial Midpoint implementation for SD3.5.

\subsection{Offline Planning and Plan Reuse}
\label{sec:planner-impl}

The Planner runs independently on one GPU before deployment. For a fixed checkpoint, dataset, and step count \((\theta,\mathcal D,N)\), it profiles the representative trajectories once, reuses that profile for 2/4/8-GPU planning, and caches each selected solver pattern and partition-boundary set under \((\theta,\mathcal D,N,M)\). Candidate enumeration and ranking are primarily CPU-side; reference profiling and endpoint verification use GPU computation. The cached artifact contains a solver pattern and temporal boundary list rather than an input-specific optimization trace; widths and per-partition step allocation follow from these boundaries. Online EGPP loads the selected solver pattern and partition boundaries from the cached artifact. The shared profile avoids repeating reference integration for each GPU count, although candidate verification must still be performed for each resulting partition configuration. A change in model, schedule, GPU count, or workload distribution can require replanning or reverification.

\subsection{Measurement Boundary}
\label{sec:measurement}

We measure \textbf{online sampler wall-clock latency} over online solver work, correction, boundary communication, and required synchronization. For multi-GPU jobs, latency is the maximum elapsed time across participating ranks. Model/data loading, warmup, offline planning, VAE decoding, CPU post-processing, quality evaluation, and plotting are excluded. GPU-time accounting separately partitions aggregate device capacity into solver work, dependency stall, scheduler delay, and retired time; these percentages are not wall-clock latency fractions. Serving uses measured request completion times, including multi-wave or multi-round execution. Full timing, quality, memory, repetition, and randomness protocols appear in Appendix~\ref{app:measurement}.

\section{Evaluation}
\label{sec:evaluation}

\subsection{Experimental Setup}
\label{sec:setup}

\textbf{Platform and workloads.} Experiments use one server with \textbf{8$\times$NVIDIA H20 96-GB GPUs} and CUDA 12.4. CFM uses pretrained LOOM-CFM checkpoints~\cite{davtyan2025faster} for \textbf{CIFAR10 (32$\times$32), ImageNet32 (32$\times$32), ImageNet64 (64$\times$64), and FFHQ256 (256$\times$256 latent)}. SD3.5 Large runs text-conditioned generation on \textbf{COCO2014 \texttt{val2014}}, at \textbf{1024$\times$1024}, \textbf{CFG=4.5}, and \textbf{shift=3.0}. We evaluate \textbf{16/24/32 steps} with \textbf{2/4/8 GPUs}, using one temporal partition per GPU; the primary settings are 24-step CFM and 32-step SD3.5.

\textbf{Methods and correction settings.} Serial is single-GPU Midpoint, and all Parareal variants use Euler coarse propagation with \textbf{4/2/1 coarse steps per partition} on 2/4/8 GPUs. Main CFM runs use \(\tau=0.1\) and \(R_{\max}=2\); the execution-efficiency comparison uses \(\tau=0\) with the same budget for Classical and EGPP. HSA/PR ablations use \(\tau=0.1\) and correction caps \(R_{\max}=4/8\) on 4/8 GPUs, respectively. SD3.5 does \textbf{not} use tolerance-based early stopping, instead running up to \(R_{\max}=2\) corrections; although \(\tau=0.1\) is present in the shared configuration, it is not used to terminate SD3.5. Planner defaults are \(K=16\), Q90 difficulty aggregation, hardest-8 verification, \(\epsilon_{\mathrm{val}}=0.05\), and \(\lambda=1.2\). \textbf{Full = EGPP + HSA + PR.}

\textbf{Protocol.} Main CFM latency uses \(B=1\), 8 warmup samples, and 200 measured samples; CFM FID uses 10,000 generated samples per method. SD3.5 latency uses 100 samples and quality uses 1,000 COCO2014 samples. Execution-efficiency, HSA/PR ablation, sensitivity, and serving microbenchmarks use their specified warmup and five measured repetitions; tables report means, with standard deviations shown where explicitly indicated. Unless explicitly studying batching in Section~\ref{sec:serving}, experiments use \(B=1\). Appendix~\ref{app:measurement} documents the detailed protocols.

\subsection{Online Sampling Performance and Generation Quality}
\label{sec:e2e}

\begin{table*}[!t]
\centering
\caption{\textbf{Online sampling performance and quality.} Speedups are relative to single-GPU Serial Midpoint; $\Delta$FID is Full minus Serial FID, and paired Rel-L2 compares output endpoints with Serial Midpoint. Values are reported at the primary sampling-step/GPU settings.}
\label{tab:main-results}
\vskip 0.1in
\begin{tabular}{lrrrrrrrr}
\toprule
Model / Dataset & Steps & GPUs & Serial (s) & Full (s) & \textbf{Speedup} & $\Delta$FID & Rel-L2 & CLIP \\
\midrule
CFM / CIFAR10 & 24 & 8 & 0.4117 & 0.1577 & \textbf{2.61$\times$} & $-0.1790$ & 0.0205 & --- \\
CFM / ImageNet32 & 24 & 8 & 0.6349 & 0.2594 & \textbf{2.45$\times$} & $+0.5139$ & 0.0350 & --- \\
CFM / ImageNet64 & 24 & 8 & 0.4793 & 0.1837 & \textbf{2.61$\times$} & $+0.2156$ & 0.0486 & --- \\
CFM / FFHQ256 & 24 & 8 & 0.5701 & 0.2273 & \textbf{2.51$\times$} & $+0.3290$ & 0.0263 & --- \\
SD3.5 Large / COCO2014 & 32 & 8 & 42.06 & 13.17 & \textbf{3.19$\times$} & $-0.5063$ & 0.3357 & 0.3294 \\
\bottomrule
\end{tabular}
\vskip 0.1in
\end{table*}

Across the four 24-step CFM workloads, Full achieves a \textbf{2.45$\times$--2.61$\times$ online sampling speedup} while paired Rel-L2 remains \textbf{0.0205--0.0486}. CIFAR10 also reaches \textbf{3.13$\times$} at 32 steps/8 GPUs. For SD3.5 Large, latency drops from \textbf{42.06~s to 13.17~s} at 32 steps/8 GPUs (\textbf{3.19$\times$}). Its paired Rel-L2 is \textbf{0.3357}, compared with \textbf{0.0205--0.0486} for CFM, highlighting model-dependent latency--fidelity behavior under the two-correction budget. Table 1 and Appendix~\ref{app:extended-quality} report fixed-seed FID/CLIP measurements and detailed paired endpoint errors.

\subsection{Scalability}
\label{sec:scalability}

\begin{figure*}[!t]
\centering
\includegraphics[width=\textwidth]{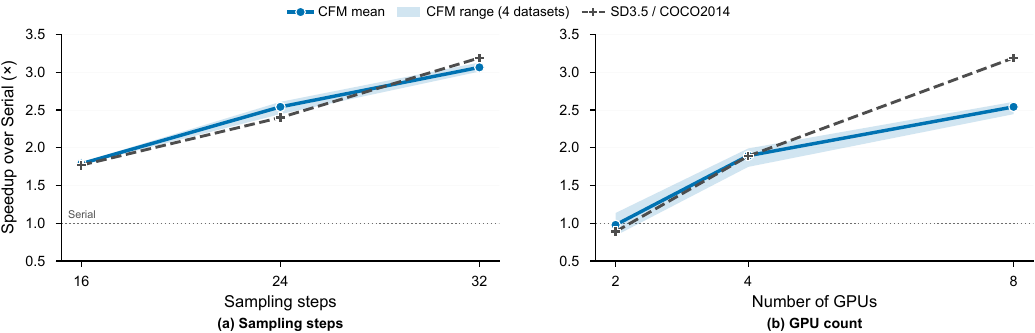}
\caption{\textbf{Scalability.} (a) Speedup versus sampling steps at 8 GPUs. (b) Speedup versus GPU count for 24-step CFM and 32-step SD3.5. The CFM curve reports the mean and min--max range across four workloads; SD3.5 is shown separately. All speedups use single-GPU Serial Midpoint.}
\label{fig:scalability}
\end{figure*}

Fig.~\ref{fig:scalability} shows that as steps increase from \textbf{16 to 32} on eight GPUs, mean CFM speedup grows from \textbf{1.79$\times$ to 3.06$\times$} (individual 32-step values approximately \textbf{3.0$\times$--3.13$\times$}); SD3.5 grows from \textbf{1.77$\times$ to 3.19$\times$}. At the primary step counts, mean CFM speedup grows from approximately \textbf{0.98$\times$ (2 GPUs)} to \textbf{2.54$\times$ (8 GPUs)}, and SD3.5 from \textbf{0.89$\times$ to 3.19$\times$}. This trend suggests better overhead amortization with more work per partition. The strongest scaling gains arise when longer trajectories provide sufficient fine-solver work to amortize per-partition overhead. Full per-dataset scaling grids appear in Appendix~\ref{app:full-scaling}.

\subsection{Mechanism Ablation}
\label{sec:ablation}

\begin{figure*}[!t]
\centering
\includegraphics[width=\textwidth]{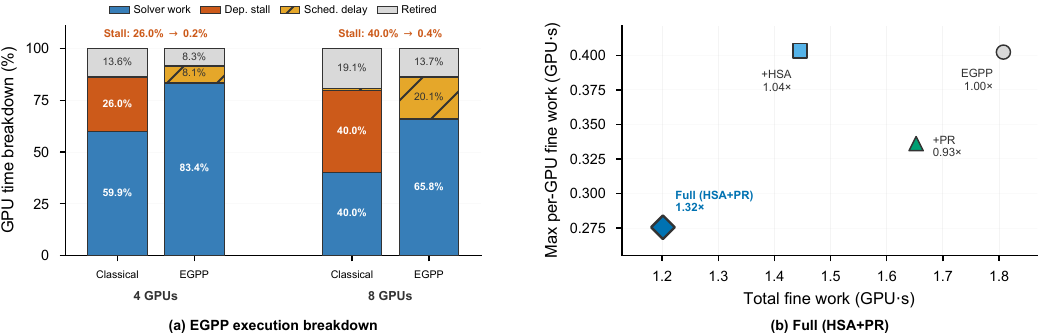}
\caption{\textbf{Mechanism ablations.} (a) Classical versus EGPP GPU-time decomposition on 4/8 GPUs in exact mode (\(\tau=0\), equal \(R_{\max}=2\) correction budget). (b) EGPP, +HSA, +PR, and Full at 8 GPUs (\(\tau=0.1\), \(R_{\max}=8\)); axes are measured total and maximum-per-GPU fine GPU$\cdot$s, and labels are sampling speedup relative to EGPP.}
\label{fig:ablation}
\end{figure*}

\textbf{EGPP removes dependency-critical waiting.} In Fig.~\ref{fig:ablation}(a), Classical dependency stall on 8 GPUs is \textbf{40.04\%}, versus \textbf{0.41\%} for EGPP, and speedup over Serial increases from \textbf{1.32$\times$ to 2.30$\times$}. The 4-GPU results show the same direction (\textbf{26.04\% to 0.21\%} dependency stall). Measured redundant NFE on eight GPUs falls from \textbf{5.83\%} (Classical) to \textbf{0.00\%} (EGPP), supporting exactness-gated skipping and retirement. With dependency stall reduced to \textbf{0.41\%} at eight GPUs, the remaining \textbf{20.15\%} scheduler delay identifies scheduling overhead beyond EGPP's dependency-propagation target.

\textbf{HSA and PR jointly reduce total fine work and the maximum per-GPU fine workload.} Under the separate eight-GPU ablation budget, HSA lowers measured total fine work from \textbf{1.8078 to 1.4454 GPU$\cdot$s}, but maximum per-GPU fine work remains near \textbf{0.403 GPU$\cdot$s}, yielding \textbf{1.04$\times$} over EGPP. PR alone lowers maximum per-GPU fine work to \textbf{0.3361 GPU$\cdot$s}, with \textbf{1.6524 GPU$\cdot$s} total fine work and a measured speedup ratio of \textbf{0.93$\times$} relative to EGPP, motivating joint optimization of work reduction and load balance. With both mechanisms, Full reaches \textbf{1.2014 GPU$\cdot$s} total fine work and \textbf{0.2755 GPU$\cdot$s} maximum per-GPU work, yielding \textbf{1.32$\times$} over EGPP. Eq.~\eqref{eq:costrisk} supplies the normalized planning cost, while Fig.~\ref{fig:ablation}(b) evaluates realized fine work in GPU$\cdot$s. The joint improvement is therefore supported by both fine-work dimensions and the measured sampling result. Detailed 4/8-GPU results are in Appendix~\ref{app:detailed-ablation}.

\subsection{Offline Planning Overhead}
\label{sec:offline-overhead}

The Planner incurs one-time deployment overhead, excluded from online generation latency. Table~\ref{tab:planner-overhead} reports the maximum observed CFM costs across 16/24/32-step configurations and SD3.5's primary 32-step configuration. Single-plan time is the maximum observed cost for one GPU target; full-suite time includes shared profiling and all 2/4/8-GPU plans.

\begin{table*}[!t]
\centering
\caption{\textbf{Offline Planner overhead.} Peak memory is the incremental peak memory during profiling; CFM values are per-dataset maxima over the tested step counts rather than necessarily one common configuration.}
\label{tab:planner-overhead}
\begin{tabular}{lrrrr}
\toprule
Model / Dataset & Profiling (s) & Single-plan (s) & Full suite (s) & Peak memory (GB) \\
\midrule
CFM / CIFAR10 & $\le 1.43$ & $\le 1.55$ & $\le 3.53$ & $\le 0.29$ \\
CFM / ImageNet32 & $\le 1.06$ & $\le 1.57$ & $\le 3.75$ & $\le 0.34$ \\
CFM / ImageNet64 & $\le 4.37$ & $\le 5.04$ & $\le 11.31$ & $\le 1.42$ \\
CFM / FFHQ256 & $\le 2.39$ & $\le 2.26$ & $\le 4.75$ & $\le 1.80$ \\
SD3.5 Large / COCO2014 & 831.18 & 1846.84 & 4195.02 & 1.01 \\
\bottomrule
\end{tabular}
\end{table*}

For CFM, full 2/4/8-GPU planning costs at most \textbf{11.31~s} among the reported configurations, with incremental profiling memory below \textbf{1.9~GB}. Reference profiling and endpoint verification dominate candidate enumeration and ranking. SD3.5's 32-step full suite costs \textbf{4195.02~s} and is substantially more expensive because model evaluations are costly. Amortizing one-time planning against per-generation savings gives approximately \textbf{14 CIFAR10} or \textbf{145 SD3.5} generations under the primary eight-GPU settings. Appendix~\ref{app:planner-overhead} details the per-step planning breakdown (including other SD3.5 step counts).

\subsection{Serving Regime}
\label{sec:serving}

\begin{figure*}[!t]
\centering
\includegraphics[width=\textwidth]{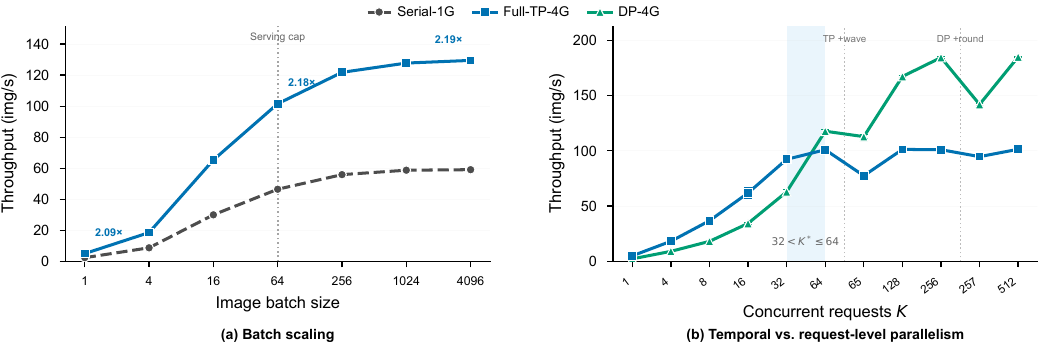}
\caption{\textbf{Serving regimes (CIFAR10, 24 steps, 4 GPUs; five measured repetitions).} (a) Serial-1G versus Full-TP-4G image-batch throughput; the \(B=64\) serving cap is operational rather than a memory limit. (b) Full-TP-4G versus request-level DP-4G across concurrent requests; TP waves and DP rounds yield discrete capacity boundaries.}
\label{fig:serving-regime}
\end{figure*}

\textbf{Batch composition.} In Fig.~\ref{fig:serving-regime}(a), across \(B=1\) to \(4096\), both Serial and Full-TP improve throughput with batching, while Full-TP maintains an approximately \textbf{2.09$\times$--2.19$\times$} throughput advantage, indicating that temporal parallelism can coexist with batch parallelism rather than replacing it.

\textbf{Request-level crossover.} In panel (b), under simultaneous requests, TP has higher measured throughput for every tested \(K\le32\); DP first exceeds TP at \textbf{\(K=64\)}. The measured throughput crossover lies in \textbf{\(32<K^\star\le64\)} for this four-GPU serving configuration. Additional TP waves or DP rounds cause discrete throughput drops at capacity boundaries. TP is attractive when independent requests are scarce; DP becomes more effective as request concurrency increases. Model cost, memory, batching capacity, and latency SLOs determine the operating point; Appendix~\ref{app:measurement} and~\ref{app:serving-boundary} provide protocols and boundary measurements.

\section{Related Work}
\label{sec:related-work}

\textbf{Fast sampling.} DPM-Solver~\cite{lu2022dpmsolver}, UniPC~\cite{zhao2023unipc}, and optimized schedules~\cite{sabour2024align} reduce the evaluations or discretization cost of serial diffusion inference; Bespoke Non-Stationary Solvers~\cite{shaul2024bespoke} and CAT-Flow~\cite{li2026catflow} optimize solvers or adapt FM steps. Progressive Distillation~\cite{salimans2022progressive}, Consistency Models~\cite{song2023consistency}, and Shortcut Models~\cite{frans2025shortcut} instead alter training or model behavior to support few-step generation. FlowMatch-Parallel is complementary: it parallelizes the remaining trajectory of a pretrained model rather than further shortening it.

\textbf{Parallel-in-Time generation.} Classical Parareal~\cite{lions2001parareal} exposes concurrency via coarse prediction and iterative correction. Event-based Parareal~\cite{berry2012event} established data-ready, cross-iteration scheduling with dynamic task placement. ParaDiGMS~\cite{shih2023parallel}, ParaTAA~\cite{tang2024accelerating}, ParaSolver~\cite{lu2025parasolver}, and ParaFlow~\cite{lu2026paraflow} explore Picard/fixed-point formulations, nonlinear-system reformulation, or hierarchical parallel solvers. SRDS~\cite{selvam2024selfrefining} uses pipelined Parareal refinement and early convergence for diffusion sampling. For low-step FM, FlowMatch-Parallel combines a static GPU-partitioned dependency graph and exactness-gated work elimination with flow-aware heterogeneous fine-solver assignment and partition rebalancing.

\textbf{Distributed generative inference.} DistriFusion~\cite{li2024distrifusion}, AsyncDiff~\cite{chen2024asyncdiff}, PipeFusion~\cite{fang2025pipefusion}, ScaleFusion~\cite{yang2025scalefusion}, and db-SP~\cite{chen2026dbsp} exploit spatial, layer/pipeline, or sequence parallelism. DiffServe~\cite{ahmad2025diffserve} and StreamDiffusionV2~\cite{feng2026streamdiffusionv2} optimize inference orchestration and serving. These approaches optimize different computational dimensions, while FlowMatch-Parallel targets intra-job sampling latency and complements batching and request-level DP in the regimes characterized in Section~\ref{sec:serving}.

\section{Discussion and Limitations}
\label{sec:discussion}

Temporal parallelism is most beneficial when each partition carries sufficient fine-solver work to amortize boundary communication and pipeline overhead. This explains the stronger gains at longer trajectories and higher GPU counts, while the serving experiments identify concurrency-dependent choices between TP and DP. Queue depth and latency SLOs provide natural signals for future adaptive selection among Serial, TP, DP, and hybrid execution.

The cached static plan is reused within a fixed model, sampling-grid, GPU-count, and workload configuration; configuration changes or substantial distribution shifts may require replanning or reverification. The hardest-8 check evaluates solver-plan endpoint error on selected profiling trajectories, complementing the separate correction-budget and runtime evaluations. For SD3.5, the $R_{\max}=2$ configuration achieves 3.19$\times$ speedup with paired Rel-L2 of 0.3357, characterizing a model-dependent latency--fidelity trade-off. The evaluation focuses on single-node H20 execution with AB2/Midpoint solvers and controlled serving workloads; cross-node communication, production queueing, and dynamic GPU regrouping remain outside the evaluated configurations.

\section{Conclusion}
\label{sec:conclusion}

FlowMatch-Parallel exploits sampling-time parallelism for low-step FM inference through two complementary optimizations: \textbf{EGPP} shortens the dependency-critical path using ready-boundary propagation and exactness-gated skipping/retirement, while the offline \textbf{Flow-Aware Planner} reduces and rebalances fine work through HSA/PR and caches plans screened and checked on profiling trajectories. It delivers \textbf{2.45$\times$--2.61$\times$} speedup on four 24-step CFM workloads and \textbf{3.19$\times$} on 32-step SD3.5 Large with eight GPUs. Mechanism ablations, numerical-quality evaluations, and serving experiments explain these gains and identify the deployment regimes where temporal parallelism is most effective.

\section*{Acknowledgments}

This work was partially supported by the National Natural Science Foundation of China (Grant No. 12471368).

\bibliography{refs}
\bibliographystyle{mlsys2025}

\section*{AI Usage Disclosure}
OpenAI ChatGPT was used iteratively for research planning, literature exploration, technical discussions, and English translation and editing of the Abstract, Introduction, System Design, Evaluation, Related Work, and Conclusion. OpenAI Codex was used iteratively to draft and revise research and plotting code, debug implementations, analyze experimental outputs, prepare LaTeX figures and tables, check numerical and cross-section consistency, verify bibliography metadata, and review submission formatting. Both tools provided suggestions, draft text, code, and audit feedback rather than independent experimental evidence. The authors made the research and system-design decisions, executed and checked the reported experiments, reviewed AI-assisted code and prose, compared reported numerical results against experimental records, and checked citations against source publications. The authors retain full responsibility for the methods, results, references, and conclusions.

\clearpage
\appendix
\makeatletter
\setlength{\@fptop}{0pt}
\setlength{\@fpsep}{8pt}
\setlength{\@fpbot}{0pt plus 1fil}
\setlength{\@dblfptop}{0pt}
\setlength{\@dblfpsep}{8pt}
\setlength{\@dblfpbot}{0pt plus 1fil}
\makeatother
\renewcommand{\topfraction}{0.85}
\renewcommand{\textfraction}{0.10}
\renewcommand{\floatpagefraction}{0.80}
\renewcommand{\dbltopfraction}{0.85}
\renewcommand{\dblfloatpagefraction}{0.80}
\counterwithin{table}{section}
\counterwithin{figure}{section}
\counterwithin{equation}{section}
\renewcommand*{\theHtable}{\theHsection.\arabic{table}}
\renewcommand*{\theHfigure}{\theHsection.\arabic{figure}}
\renewcommand*{\theHequation}{\theHsection.\arabic{equation}}
\section{Additional Numerical and Offline-Planning Details}
\label{app:algorithmic}

This appendix provides numerical conventions and implementable details for the Parareal update, EGPP's two runtime mechanisms, and the Planner's cost/risk/endpoint criteria. The controlled-coarsening sensitivity \(S[k,i]\) of Section~\ref{sec:temporal-heterogeneity} is a characterization experiment, \textbf{not} the deployed local surrogate \(d_{k,i}\).

\subsection{Numerical Conventions, Convergence, and Controlled Coarsening}
\label{app:numerical-config}

CFM's Serial baseline uses single-GPU \texttt{torchdiffeq} Midpoint; SD3.5 uses the corresponding serial Midpoint implementation in its pipeline. Every temporal-parallel configuration uses Euler for coarse propagation (4/2/1 coarse steps per partition for 2/4/8 GPUs), with AB2 (Euler-started per partition) and Midpoint as fine-solver choices. Their normalized costs, \(c_{\mathrm{AB2}}=1\) and \(c_{\mathrm{MP}}=2\), count velocity evaluations rather than predicting measured GPU time.

Regular CFM execution uses \(\tau=0.1\) and \(R_{\max}=2\). With endpoint at correction \(p\) denoted \(x_T^p\), CFM may stop when the relative endpoint change falls below \(\tau\):

\begin{equation}
\label{eq:app-cfm-stop}
\delta_p=\frac{\|x_T^p-x_T^{p-1}\|_2}{\|x_T^{p-1}\|_2+\varepsilon}\le\tau.
\end{equation}

This \textbf{global convergence} check is distinct from EGPP's partition-level exactness. In the execution-efficiency comparison, \(\tau=0\) and Classical and EGPP use the same \(R_{\max}=2\) correction-iteration budget. The correction-budget sensitivity sweep also sets \(\tau=0\) and varies \(R_{\max}\in\{1,2,3,4\}\). SD3.5 has \(\tau=0.1\) in the shared configuration but \textbf{does not use tolerance-based early stopping}; it executes up to \(R_{\max}=2\) correction iterations. Finite corrections do not guarantee bitwise identity with Serial Midpoint.

For controlled coarsening (Section~\ref{sec:temporal-heterogeneity}), a 24-interval all-reference trajectory performs two Midpoint half-steps in each interval. Each perturbation replaces only the tested interval with one full Midpoint step, keeping all others unchanged. Sensitivity is measured at the final endpoint using the paper's \(S[k,i]\); heterogeneity \(H[k]\) and leave-one-out rank correlation \(C[k]\) are computed across intervals/inputs. CFM/CIFAR10 and CFM/ImageNet64 use 100 trajectories each, and SD3.5/COCO2014 uses 16.

\subsection{EGPP Dependencies and Exactness}
\label{app:egpp-details}

For partition \(i\) at correction iteration \(p\), write \(F_i^p=\mathcal F_i(x_i^p)\), \(G_{\mathrm{old},i}^p=\mathcal G_i(x_i^p)\), and \(G_{\mathrm{new},i}^{p+1}=\mathcal G_i(x_i^{p+1})\). The fine and old-coarse terms can be evaluated from the previous-iteration boundary; the new-coarse term cannot start until the corrected boundary \(x_i^{p+1}\) is forwarded by the upstream partition. EGPP caches ready terms and immediately propagates corrected boundaries, without iteration-level global barriers.

For zero-based partition index \(i\) and correction index \(p\), the Parareal prefix-exactness invariant gives \(x_i^{p+1}=x_i^p\) for \(i\le p\). Consequently, \(\mathcal G_i(x_i^{p+1})=\mathcal G_i(x_i^p)\), and the update reduces to \(x_{i+1}^{p+1}=\mathcal F_i(x_i^p)\). After this structurally exact output is committed, the partition can be retired from subsequent correction tasks while its committed boundary remains available downstream. Skipping at the transition and retirement in subsequent iterations remove different kinds of redundant work. Neither is triggered merely by a small global tolerance value. Boundary states and coarse outputs are exchanged through asynchronous NCCL point-to-point communication; CFM's optional convergence aggregation communicates only a scalar through \texttt{all\_reduce}.

\begin{algorithm}[t]
\caption{EGPP: Dependency-Ready Parareal Execution}
\label{alg:egpp}
\begin{algorithmic}[1]
\STATE \textbf{Input:} Propagators $\mathcal F_i,\mathcal G_i$; correction cap $R_{\max}$
\STATE Initialize coarse boundaries $x_i^0$ and available coarse outputs.
\STATE Construct dependency-ready tasks for the correction iterations.
\FOR{each ready partition-iteration task $(i,p)$}
    \STATE Compute/cache $\mathcal F_i(x_i^p)$ when $x_i^p$ is ready.
    \IF{$i\le p$ (structurally exact input prefix)}
        \STATE $x_{i+1}^{p+1}\gets\mathcal F_i(x_i^p)$.
        \STATE Skip coarse correction work.
    \ELSE
        \STATE Obtain/cache $\mathcal G_i(x_i^p)$.
        \STATE Await $x_i^{p+1}$ and obtain $\mathcal G_i(x_i^{p+1})$.
        \STATE $x_{i+1}^{p+1}\gets
        \mathcal F_i(x_i^p)+\mathcal G_i(x_i^{p+1})-\mathcal G_i(x_i^p)$.
    \ENDIF
    \STATE Commit and forward $x_{i+1}^{p+1}$ when ready.
    \STATE Retire a partition after its exact output is committed.
\ENDFOR
\STATE Stop at $R_{\max}$ or an enabled global stopping criterion.
\end{algorithmic}
\end{algorithm}

The task order is dependency-driven rather than iteration-synchronous. In the standard Parareal correction path, caching and reordering preserve the operands of the original update. For a structurally exact prefix, the two coarse terms cancel, allowing the fine-only update without altering the corresponding correction. This local exactness property enables redundant-work elimination within the finite correction schedule.

\subsection{Temporal Difficulty Surrogate on CFM and SD3.5 Grids}
\label{app:temporal-profile}

For each fixed \((\theta,\mathcal D,N)\), the Planner runs \(K=16\) representative all-Midpoint trajectories, caching states \(x_{k,i}\) and velocities \(u_{k,i}=v_\theta(x_{k,i},t_i)\). The dataset profile is reused when producing plans for 2, 4, and 8 GPUs; the same reference trajectories also support endpoint verification.

On the uniform CFM grid, \(t_i=i/N\) and \(h=1/N\). For interior points, the curvature proxy and AB2 coefficient are

\begin{equation}
\label{eq:app-cfm-curvature}
J_{k,i}=\frac{u_{k,i+1}-2u_{k,i}+u_{k,i-1}}{h^2},\qquad
\alpha_i=\frac{5}{12}h^3.
\end{equation}

Boundary locations use the corresponding one-sided second-order finite-difference stencil. The main-paper surrogate therefore uses \(\Delta_i=h\) in its denominator.

For SD3.5, the Planner uses the \textbf{native non-uniform \(\sigma\) schedule}, with interval width \(\Delta_i=\sigma_i-\sigma_{i+1}>0\), rather than replacing it with a uniform grid. Its temporal difference \(J_{k,i}\) is evaluated at these non-uniform locations, and the variable-step truncation coefficient is

\begin{equation}
\label{eq:app-sd35-coeff}
\alpha_i=\begin{cases}
\frac{5}{12}\Delta_0^3, & i=0,\\[2pt]
\frac{\Delta_i^2(2\Delta_i+3\Delta_{i-1})}{12}, & i\ge 1.
\end{cases}
\end{equation}

For either grid, \(d_{k,i}=\alpha_i\|J_{k,i}\|_2/(\Delta_i\|u_{k,i}\|_2+\varepsilon)\) and \(D_i=Q_{90,k}(d_{k,i})\), as in the main paper. This surrogate ranks local numerical difficulty and supplies the risk scores used for subsequent endpoint verification.

\subsection{Candidate Construction, Screening, Verification, and Caching}
\label{app:hsa-pr-construction}

HSA enumerates all \(2^M\) AB2/Midpoint solver patterns for \(M\le8\). PR allocates widths inversely to normalized solver cost (main-paper Eq.~\eqref{eq:pr}); it converts the continuous target \(\tilde w_j\) into integer widths by floor-plus-largest-remainder rounding while enforcing \(w_j\ge1\) and \(\sum_jw_j=N\). The ideal AB2:Midpoint width ratio is \(2{:}1\). Candidate enumeration and ranking are primarily CPU-side; reference profiling and endpoint checks run on the GPU.

For each candidate \(P\), the main text defines total normalized work \(C(P)\) and risk \(\bar R(P)\) over AB2-assigned intervals. For patterns containing AB2, screening uses the median/MAD threshold, with default \(\lambda=1.2\):

\begin{equation}
\label{eq:app-risk-threshold}
\tau_J=\operatorname{median}_{P}(\bar R(P))
+\lambda\,\operatorname{MAD}_{P}(\bar R(P)),
\qquad \lambda=1.2.
\end{equation}

The median and median absolute deviation are calculated over the screened candidate-risk distribution, excluding the all-Midpoint fallback. After screening, candidates are grouped by increasing \(C(P)\) and ranked within each cost group by increasing \(\bar R(P)\); \textbf{at most the Top-3 candidates per cost group} undergo endpoint verification.

Hardest-8 verification selects the eight profiling trajectories with the largest cumulative difficulty \(\Gamma_k=\sum_{i=0}^{N-1}d_{k,i}\). For each candidate, the \(Q_{90}\) of their paired relative endpoint errors against all-Midpoint references must satisfy \(E(P)\le\epsilon_{\mathrm{val}}=0.05\) (main-paper Eq.~\eqref{eq:verify}). The cost-first search accepts the first candidate passing the profiling-set endpoint check; if none passes, it retains the all-Midpoint fallback.

\begin{algorithm}[t]
\caption{Flow-Aware Planner}
\label{alg:planner}
\begin{algorithmic}[1]
\STATE \textbf{Input:} checkpoint \(\theta\), workload \(\mathcal D\), steps \(N\), GPU count \(M\)
\STATE Midpoint-profile \(K=16\) trajectories and compute \(D_i\) (reuse per \(\theta,\mathcal D,N\)).
\STATE Enumerate \(2^M\) solver patterns and apply inverse-cost PR plus integer rounding.
\STATE Calculate normalized work/risk; screen with median plus \(\lambda\cdot\mathrm{MAD}\).
\STATE Visit cost groups in ascending order, then risk-ranked candidates.
\STATE Verify at most three plans per group on the hardest eight trajectories.
\STATE Return the first plan with \(E(P)\le\epsilon_{\mathrm{val}}\); otherwise use all-Midpoint.
\STATE Cache the solver pattern and boundaries under \((\theta,\mathcal D,N,M)\).
\end{algorithmic}
\end{algorithm}

The accepted plan is static and input-independent for the fixed configuration; runtime EGPP neither recomputes the profile nor runs verification. For \textbf{CIFAR10, 24 steps, 4 GPUs}, an accepted plan is \texttt{MP/AB2/AB2/AB2} with temporal widths \texttt{3/7/7/7}, \(C(P^\star)=27\), and \(E(P^\star)=0.02621\). This is an experimental accepted plan; Fig.~\ref{fig:system-overview}'s \texttt{MP/AB2/MP/AB2} and \texttt{4/8/4/8} are \textbf{illustrative only}.

\FloatBarrier
\section{Runtime and Measurement Methodology}
\label{app:measurement}

\subsection{Job Timing and Repetitions}
\label{app:latency-throughput}

Each rank records its elapsed time \(T_r\); the online sampler latency is the maximum across the \(M\) ranks, \(T_{\mathrm{job}}=\max_{r=1,\ldots,M}T_r\). Speedup is \(T_{\mathrm{Serial}}/T_{\mathrm{method}}\) and image-batch throughput is \(B/T_{\mathrm{job}}\). The timing window includes online fine/coarse computation, corrections, boundary transfers, EGPP scheduling, and required synchronization. It excludes model/data loading, warmup, offline planning, VAE decoding, CPU post-processing, quality assessment, and plotting.

Main CFM latency uses eight warmup images and one measured 200-image pass; SD3.5 main latency uses 100 images. Execution-efficiency, HSA/PR, sensitivity, and serving microbenchmarks use one warmup run and five measured repetitions where specified. Each repetition's latency and throughput are computed separately. Reported means are computed across repetitions, with standard deviations displayed only where indicated; mean throughput is not obtained by inverting mean latency.

\subsection{GPU-Time Capacity and Idle Categories}
\label{app:gpu-time}

With execution span \(T_{\mathrm{span}}\), total GPU-time capacity is \(MT_{\mathrm{span}}\). Its mutually exclusive accounting categories obey

\begin{equation}
\label{eq:app-gputime}
\begin{aligned}
MT_{\mathrm{span}}&=T_{\mathrm{solver}}+T_{\mathrm{dep}}+T_{\mathrm{sched}}+T_{\mathrm{retired}},\\
T_{\mathrm{solver}}&=F+G+X+T_{\mathrm{payload}}.
\end{aligned}
\end{equation}

Here \(F,G,X,T_{\mathrm{payload}}\) denote fine solver, coarse solver, correction, and boundary/payload operations. \textbf{Dependency stall} waits for an unavailable upstream boundary; \textbf{scheduler delay} measures delay after dependencies are satisfied; \textbf{retired time} is remaining GPU capacity after the partition has no useful tasks. Derived diagnostics are \(T_{\mathrm{harmful\ idle}}=T_{\mathrm{dep}}+T_{\mathrm{sched}}\) and \(T_{\mathrm{raw\ idle}}=T_{\mathrm{dep}}+T_{\mathrm{sched}}+T_{\mathrm{retired}}\); these overlap atomic categories and are never added to their stacked breakdown. GPU-time percentages are not wall-clock latency fractions. Redundant NFE is a separately reported evaluation count and must not be conflated with scheduler delay or total GPU-time capacity.

\subsection{Concurrent Serving Protocol}
\label{app:serving-metrics}

Serving uses CIFAR10, 24 steps, and four GPUs, with \texttt{warmup\_runs=1} and \texttt{repeat\_runs=5}. The tested image batches are \(B\in\{1,4,16,64,256,1024,4096\}\), while simultaneous request counts are \(K\in\{1,4,8,16,32,64,65,128,256,257,512\}\). The operational TP wave cap is \(B=64\) (not a device-memory ceiling); DP uses at most 64 requests per GPU, giving a 4-GPU round capacity of 256.

Temporal Parallelism (TP) jointly processes one wave over GPUs; request-level DP runs independent Serial Midpoint jobs on separate GPUs. For simultaneous arrivals, request completion time \(C_j\) is measured from workload start, makespan is \(T_{\mathrm{make}}=\max_j C_j\), and throughput is \(K/T_{\mathrm{make}}\); mean and P95 completion latencies are also recorded. Any extra TP wave or DP round is timed directly, not inferred from an ideal throughput model. CPU-side source-noise construction is excluded; device materialization, scheduling, and communication are included. No interpolation is used to estimate a universal crossover: DP first exceeds TP at measured \(K=64\), implying only \(32<K^\star\le64\) for this configuration.

\subsection{Quality, Memory, and Randomness}
\label{app:quality-memory}

Paired fidelity uses Serial Midpoint as the reference, with \(\mathrm{Rel\text{-}L2}=\|x-x^{\mathrm{ref}}\|_2/(\|x^{\mathrm{ref}}\|_2+\varepsilon)\). CFM reports L1 and formal FID with 10,000 generated images per method; the real-reference sample count is 10,000 for CIFAR10 and 50,000 for ImageNet32, ImageNet64, and FFHQ256. SD3.5 uses 1,000 COCO2014 samples for FID, CLIP and paired Rel-L2; CLIP uses OpenCLIP \texttt{ViT-g-14}.

Online memory uses \texttt{torch.cuda.max\allowbreak\_memory\allowbreak\_allocated} and \texttt{torch.cuda.max\allowbreak\_memory\allowbreak\_reserved}, with peak reserved memory primary for main performance and both values reported for batching; multi-GPU memory is the maximum per-rank peak. Offline profiling memory is measured separately from online memory. CFM fixes seed 42 and pairs initial noise across methods and ranks. This is a fixed-seed comparison, \textbf{not} a claim of strict bitwise PyTorch/CuDNN determinism. SD3.5 uses the seed sequence \(100000+\mathrm{image\_id}\).

\section{Extended Experimental Results}
\label{app:extended-results}

This appendix reports detailed experimental measurements supporting the main-paper figures and tables. Speedups in the scaling and EGPP tables are relative to single-GPU Serial Midpoint; HSA/PR ablation speedups instead use the corresponding EGPP configuration. Reported values are retained at their original displayed precision.

\subsection{Complete CFM Scalability Results}
\label{app:full-scaling}

\begin{table*}[!t]
\centering
\caption{Full CFM speedups for 16/24/32 sampling steps and 2/4/8 GPUs. The four panels together contain all 36 original configurations, with values in the order Classical Parareal, EGPP, and Full. All measurements use the regular runtime configuration rather than the separate \(\tau=0\) execution-efficiency ablation.}
\label{tab:app-full-scaling}
\small
\noindent
\begin{minipage}[t]{0.485\textwidth}
\vspace{0pt}
\centering
\textbf{CIFAR10}\par\smallskip
\begin{tabular*}{\linewidth}{@{\extracolsep{\fill}}rrrrr@{}}\toprule Steps & GPUs & Classical & EGPP & Full\\\midrule
16&2&0.566$\times$&0.768$\times$&0.773$\times$\\
16&4&0.784$\times$&1.320$\times$&1.570$\times$\\
16&8&0.959$\times$&1.713$\times$&1.792$\times$\\
24&2&0.690$\times$&0.805$\times$&1.101$\times$\\
24&4&1.012$\times$&1.512$\times$&1.991$\times$\\
24&8&1.335$\times$&2.316$\times$&2.608$\times$\\
32&2&0.763$\times$&0.901$\times$&1.303$\times$\\
32&4&1.173$\times$&1.606$\times$&2.019$\times$\\
32&8&1.599$\times$&2.628$\times$&3.129$\times$\\\bottomrule
\end{tabular*}
\end{minipage}\hfill
\begin{minipage}[t]{0.485\textwidth}
\vspace{0pt}
\centering
\textbf{ImageNet32}\par\smallskip
\begin{tabular*}{\linewidth}{@{\extracolsep{\fill}}rrrrr@{}}\toprule Steps & GPUs & Classical & EGPP & Full\\\midrule
16&2&0.595$\times$&0.748$\times$&0.751$\times$\\
16&4&0.814$\times$&1.283$\times$&1.437$\times$\\
16&8&1.008$\times$&1.770$\times$&1.806$\times$\\
24&2&0.662$\times$&0.833$\times$&1.136$\times$\\
24&4&1.023$\times$&1.487$\times$&1.982$\times$\\
24&8&1.320$\times$&2.251$\times$&2.445$\times$\\
32&2&0.746$\times$&0.863$\times$&1.261$\times$\\
32&4&1.154$\times$&1.567$\times$&2.182$\times$\\
32&8&1.531$\times$&2.542$\times$&3.009$\times$\\\bottomrule
\end{tabular*}
\end{minipage}

\par\medskip\noindent
\begin{minipage}[t]{0.485\textwidth}
\vspace{0pt}
\centering
\textbf{ImageNet64}\par\smallskip
\begin{tabular*}{\linewidth}{@{\extracolsep{\fill}}rrrrr@{}}\toprule Steps & GPUs & Classical & EGPP & Full\\\midrule
16&2&0.576$\times$&0.770$\times$&0.765$\times$\\
16&4&0.820$\times$&1.372$\times$&1.640$\times$\\
16&8&1.005$\times$&1.767$\times$&1.784$\times$\\
24&2&0.687$\times$&0.840$\times$&0.836$\times$\\
24&4&0.986$\times$&1.526$\times$&1.747$\times$\\
24&8&1.315$\times$&2.337$\times$&2.607$\times$\\
32&2&0.752$\times$&0.877$\times$&0.879$\times$\\
32&4&1.140$\times$&1.569$\times$&1.768$\times$\\
32&8&1.556$\times$&2.624$\times$&3.090$\times$\\\bottomrule
\end{tabular*}
\end{minipage}\hfill
\begin{minipage}[t]{0.485\textwidth}
\vspace{0pt}
\centering
\textbf{FFHQ256}\par\smallskip
\begin{tabular*}{\linewidth}{@{\extracolsep{\fill}}rrrrr@{}}\toprule Steps & GPUs & Classical & EGPP & Full\\\midrule
16&2&0.602$\times$&0.775$\times$&0.763$\times$\\
16&4&0.822$\times$&1.347$\times$&1.662$\times$\\
16&8&1.009$\times$&1.786$\times$&1.777$\times$\\
24&2&0.683$\times$&0.848$\times$&0.841$\times$\\
24&4&1.008$\times$&1.504$\times$&1.860$\times$\\
24&8&1.321$\times$&2.279$\times$&2.506$\times$\\
32&2&0.745$\times$&0.887$\times$&0.878$\times$\\
32&4&1.144$\times$&1.591$\times$&2.064$\times$\\
32&8&1.519$\times$&2.554$\times$&3.030$\times$\\\bottomrule
\end{tabular*}
\end{minipage}
\end{table*}

At 32 steps and 8 GPUs, Full reaches 3.129$\times$, 3.009$\times$, 3.090$\times$, and 3.030$\times$ on CIFAR10, ImageNet32, ImageNet64, and FFHQ256. The complete grid captures the scaling transition from smaller GPU configurations to the strongest eight-GPU results.

\subsection{Extended Quality and SD3.5 Results}
\label{app:extended-quality}

\begin{table*}[!t]
\centering
\caption{CFM formal FID, Full paired endpoint fidelity, and L1 under 24 steps/8 GPUs (10,000 generated images per method). $\Delta$FID is Full minus Serial, as in main Table 1.}
\label{tab:app-cfm-quality}
\footnotesize
\setlength{\tabcolsep}{3pt}
\begin{tabular}{lrrrrr}\toprule Dataset & Serial FID & Full FID & $\Delta$FID & Full Rel-L2 & Full L1\\\midrule
CIFAR10&6.4729&6.2940&$-0.1790$&0.020515&0.007251\\
ImageNet32&9.4546&9.9685&$+0.5139$&0.034954&0.014210\\
ImageNet64&13.5295&13.7451&$+0.2156$&0.048592&0.016408\\
FFHQ256&6.6031&6.9321&$+0.3290$&0.026276&0.007783\\\bottomrule
\end{tabular}
\end{table*}

Under the fixed-seed evaluation protocol, CFM FID changes vary by workload; the reported $\Delta$FID values are computed from unrounded FID measurements.

\begin{table}[!t]
\centering
\caption{SD3.5 Large/COCO2014 timing over 16/24/32 steps. The 16/24-step rows compare 8-GPU Full with Serial; the 32-step rows include 2/4/8-GPU Full. Latency is based on the 100-image performance protocol. SD3.5 uses up to $R_{\max}=2$ corrections, without tolerance-based early stopping.}
\label{tab:app-sd35-performance}
\begin{tabular}{rrrrr}\toprule Steps & GPUs & Serial (s) & Full (s) & Speedup\\\midrule
16&8&21.0062&11.8515&1.77$\times$\\
24&8&31.5698&13.1396&2.40$\times$\\
32&2&42.0611&47.0364&0.89$\times$\\
32&4&42.0611&22.2301&1.89$\times$\\
32&8&42.0611&13.1661&3.19$\times$\\\bottomrule
\end{tabular}
\end{table}

\begin{table*}[!t]
\centering
\caption{SD3.5 Large/COCO2014 formal quality on 1,000 samples, 32 steps/8 GPUs. These generation times belong to the formal quality experiment and are distinct from the 100-image performance run in Table C.3.}
\label{tab:app-sd35-quality}
\small
\begin{tabular}{lrrrrrr}\toprule Method & Gen. Time (s) & Speedup & FID & CLIP & Rel-L2 Mean & Rel-L2 P90\\\midrule
Serial Midpoint&41.9308&1.00$\times$&70.3991&0.3335&0&0\\
Full&13.1622&3.19$\times$&69.8928&0.3294&0.335680&0.453475\\\bottomrule
\end{tabular}
\end{table*}

The Serial CLIP score is \textbf{0.3335} and the Full score is \textbf{0.3294}; this is a measured decrease of \textbf{0.0041}, alongside FID \textbf{70.3991 to 69.8928}. Full's paired mean Rel-L2 is \textbf{0.335680} (P90 \textbf{0.453475}), reflecting a larger endpoint deviation than in the CFM workloads.

\subsection{Detailed Mechanism Ablations}
\label{app:detailed-ablation}

\begin{table*}[!t]
\centering
\caption{Classical Parareal versus EGPP execution efficiency on CIFAR10, 24 steps, $B=1$; exact mode $\tau=0$, with the \textbf{same} $R_{\max}=2$ correction-iteration budget. One warmup and five repetitions. Atomic GPU-time categories and redundant NFE use the definitions in Appendix B.}
\label{tab:app-egpp-efficiency}
\scriptsize
\begin{tabular}{lrrrrrrr}\toprule Method & GPUs & Sampling (s) & Speedup & Dep. Stall & Sched. Delay & Retired & Redundant NFE\\\midrule
Classical&2&0.6082&0.660$\times$&10.96\%&3.11\%&5.24\%&23.33\%\\
Classical&4&0.4346&0.923$\times$&26.04\%&0.54\%&13.55\%&11.67\%\\
Classical&8&0.3030&1.324$\times$&40.04\%&0.94\%&19.05\%&5.83\%\\
EGPP&2&0.5022&0.799$\times$&0.03\%&0.05\%&30.74\%&0.00\%\\
EGPP&4&0.2765&1.451$\times$&0.21\%&8.09\%&8.31\%&0.00\%\\
EGPP&8&0.1742&2.303$\times$&0.41\%&20.15\%&13.69\%&0.00\%\\\bottomrule
\end{tabular}
\end{table*}

At eight GPUs, dependency stall falls from \textbf{40.04\% to 0.41\%}, while redundant NFE falls from \textbf{5.83\% to 0.00\%}. Remaining scheduler delay (\textbf{20.15\%}) is a distinct source of overhead.

\begin{table*}[!t]
\centering
\caption{HSA/PR mechanism ablation on CIFAR10, 24 steps, 4/8 GPUs (\(\tau=0.1\), \(R_{\max}=4/8\), respectively). Here all speedups are relative to EGPP at the same GPU count; fine work and fine maximum are \textbf{measured GPU$\cdot$s}, not the Planner's normalized work $C(P)$.}
\label{tab:app-hsa-pr}
\small
\begin{tabular}{rrrrrr}\toprule GPUs & Variant & Sampling (s) & Speedup vs EGPP & Fine GPU$\cdot$s & Fine max GPU$\cdot$s\\\midrule
4&EGPP&0.4926&1.000$\times$&1.0255&0.4060\\
4&+HSA&0.4741&1.039$\times$&0.7703&0.4050\\
4&+PR&0.5439&0.906$\times$&0.9894&0.4094\\
4&HSA+PR&\textbf{0.3432}&\textbf{1.436$\times$}&\textbf{0.6740}&\textbf{0.2633}\\
8&EGPP&0.5010&1.000$\times$&1.8078&0.4024\\
8&+HSA&0.4826&1.038$\times$&1.4454&0.4034\\
8&+PR&0.5415&0.925$\times$&1.6524&0.3361\\
8&HSA+PR&\textbf{0.3798}&\textbf{1.319$\times$}&\textbf{1.2014}&\textbf{0.2755}\\\bottomrule
\end{tabular}
\end{table*}

PR-only reuses nonuniform boundaries from the offline mixed-solver plan, with Midpoint on all partitions; it does not reapply Eq.~\eqref{eq:pr}. HSA lowers total fine work; PR-only shifts the per-GPU bottleneck but is slower alone (0.906$\times$/0.925$\times$ at 4/8 GPUs). Full combines both, achieving 1.436$\times$/1.319$\times$ over EGPP.

\subsection{Offline Planner Overhead}
\label{app:planner-overhead}

\noindent\begin{minipage}{\columnwidth}
\centering
\captionof{table}{CFM temporal-profile construction (seconds) at each sampling-step count and incremental peak profiling memory. The same profile is reused across 2/4/8-GPU planning for a fixed dataset and step count.}
\label{tab:app-cfm-profile}
\footnotesize
\setlength{\tabcolsep}{3pt}
\centering
\begin{tabular}{lrrrr}\toprule Dataset & 16 steps & 24 steps & 32 steps & Peak memory\\\midrule
CIFAR10&1.43~s&0.54~s&0.80~s&$\le0.29$~GB\\
ImageNet32&1.03~s&0.88~s&1.06~s&$\le0.34$~GB\\
ImageNet64&2.54~s&3.28~s&4.37~s&$\le1.42$~GB\\
FFHQ256&1.13~s&1.72~s&2.39~s&$\le1.80$~GB\\\bottomrule
\end{tabular}
\end{minipage}

The maximum observed full-suite costs (profiling plus all 2/4/8-GPU plans) are \textbf{3.53}, \textbf{3.75}, \textbf{11.31}, and \textbf{4.75 s} for CIFAR10, ImageNet32, ImageNet64, and FFHQ256, respectively. Candidate enumeration and ranking are millisecond-level relative to profiling and endpoint verification.

\begin{table*}[!t]
\centering
\caption{SD3.5 offline planning breakdown by sampling steps; planning times are seconds and peak memory is GB. A full suite includes the shared profile and plans for 2/4/8 GPUs.}
\label{tab:app-sd35-planner}
\small
\begin{tabular}{rrrrrrr}\toprule Steps & Profile (s) & Plan-2G & Plan-4G & Plan-8G & Full suite & Peak mem\\\midrule
16&489.44&542.80&918.04&1652.96&3603.23&1.04~GB\\
24&651.15&790.15&1333.51&2124.45&4899.26&1.01~GB\\
32&831.18&469.12&1047.87&1846.84&4195.02&1.01~GB\\\bottomrule
\end{tabular}
\end{table*}

For SD3.5, \textbf{4195.02 s} is the \textbf{32-step} full-suite cost, not the maximum across all reported step counts: the 24-step suite takes \textbf{4899.26 s}. At \textbf{32 steps/8 GPUs}, the verified solver pattern is \texttt{MP/MP/MP/MP/AB2/AB2/AB2/AB2}, widths \texttt{3/3/3/3/5/5/5/5}, and accepted error \(E(P^\star)=0.04336\).

\subsection{Serving Boundary Measurements}
\label{app:serving-boundary}

\begin{table*}[!t]
\centering
\smallskip
\begin{minipage}[t]{0.48\textwidth}
\vspace{0pt}
\centering
\captionof{table}{Selected image-batch throughput points for CIFAR10, 24 steps, four GPUs; throughput is images/s.}
\label{tab:app-batch-scaling}
\begin{tabular}{rrr}\toprule Batch $B$ & Serial & Full-TP\\\midrule
1&2.414&5.050\\
64&46.502&101.565\\
4096&59.103&129.492\\\bottomrule
\end{tabular}
\end{minipage}\hfill
\begin{minipage}[t]{0.48\textwidth}
\vspace{0pt}
\centering
\captionof{table}{Selected request-concurrency boundary points under four-GPU DP versus Full-TP; throughput is images/s.}
\label{tab:app-request-concurrency}
\begin{tabular}{rrr}\toprule $K$ & DP-4G & Full-TP-4G\\\midrule
32&62.903&92.301\\
64&117.711&100.942\\
65&112.801&77.479\\
256&184.316&100.993\\
257&141.905&94.726\\\bottomrule
\end{tabular}
\end{minipage}
\end{table*}

DP first exceeds TP at $K=64$, placing the measured crossover within $32<K^\star\le64$ for this configuration. The TP wave boundary at \(K=64\rightarrow65\) and DP round boundary at \(K=256\rightarrow257\) explain the discrete throughput drops. 

\FloatBarrier

\section{Hyperparameter Sensitivity}
\label{app:sensitivity}

All sweeps use CIFAR10, 24 steps, four GPUs, \(B=1\), \(K=16\) profiling trajectories, 200 measured samples, eight warmup images, and five online measurement repetitions per setting. Defaults are \(R_{\max}=2\), \(\epsilon_{\mathrm{val}}=0.05\), and \(\lambda=1.2\). The Serial Midpoint reference and temporal profile are reused. The \(R_{\max}\) sweep fixes the default static plan and uses \textbf{\(\tau=0\)}; the \(\epsilon_{\mathrm{val}}\) and \(\lambda\) sweeps \textbf{regenerate plans} from the shared temporal profile without changing the online correction budget.

\subsection{Maximum Correction Iterations}
\label{app:rmax}

\noindent\begin{minipage}{\columnwidth}
\centering
\captionof{table}{Latency--fidelity sweep with \(\tau=0\) and the default static plan; \(R_{\max}\) is fully exercised.}
\label{tab:app-rmax}
\footnotesize
\setlength{\tabcolsep}{3pt}
\centering
\begin{tabular}{rrrrr}\toprule $R_{\max}$ & Sampling (s) & Speedup & Rel-L2 & L1\\\midrule
1&0.1288 $\pm$ 0.0009&3.15$\times$&0.04021&0.01419\\
2&0.1898 $\pm$ 0.0018&2.14$\times$&0.01796&0.00664\\
3&0.2496 $\pm$ 0.0024&1.63$\times$&0.01594&0.00613\\
4&0.3079 $\pm$ 0.0035&1.32$\times$&0.01590&0.00612\\\bottomrule
\end{tabular}
\end{minipage}

From one to two corrections, Rel-L2 decreases from \textbf{0.04021 to 0.01796} at a latency cost; additional corrections provide much smaller gains while increasing runtime. The default \(R_{\max}=2\) provides a practical latency--fidelity balance for the evaluated configuration.

\subsection{Endpoint Verification Threshold}
\label{app:epsilon-val}

\noindent\begin{minipage}{\columnwidth}
\centering
\captionof{table}{Planner tolerance sweep; each \(\epsilon_{\mathrm{val}}\) value triggers offline plan selection from the reused profile.}
\label{tab:app-epsilon-val}
\footnotesize
\setlength{\tabcolsep}{3pt}
\textbf{Offline Plan Selection}\par\smallskip
\begin{tabular}{r l r r}\toprule
$\epsilon_{\mathrm{val}}$ & Selected Pattern & $C(P)$ & $E(P^\star)$\\\midrule
0.025&\texttt{MP/AB2/AB2/MP}&32&0.01527\\
0.05&\texttt{MP/AB2/AB2/AB2}&27&0.02621\\
0.10&\texttt{AB2/AB2/AB2/MP}&27&0.06294\\
0.20&\texttt{AB2/AB2/AB2/MP}&27&0.06294\\\bottomrule
\end{tabular}

\smallskip
\textbf{Planning and Online Performance}\par\smallskip
\begin{tabular}{r r r r r}\toprule
$\epsilon_{\mathrm{val}}$ & $T_{\mathrm{plan}}$ & Sampling & Speedup & Rel-L2\\\midrule
0.025&0.7738~s&0.2057~s&1.97$\times$&0.01002\\
0.05&0.4876~s&0.1904~s&2.13$\times$&0.01796\\
0.10&0.2447~s&0.1896~s&2.14$\times$&0.02504\\
0.20&0.2531~s&0.1884~s&2.16$\times$&0.02504\\\bottomrule
\end{tabular}
\end{minipage}

A stricter verification tolerance selects the more conservative \texttt{MP/AB2/AB2/MP} plan and lowers paired Rel-L2, while looser tolerances permit cheaper patterns. This parameter acts through \textbf{offline plan selection}, not the number of online corrections.

\subsection{Risk-Screening Scale}
\label{app:risk-scale}

The screening threshold follows Appendix~\ref{app:algorithmic}, \(\tau_J=\operatorname{median}(\bar R)+\lambda\operatorname{MAD}(\bar R)\); the all-Midpoint plan remains an available fallback.

\noindent\begin{minipage}{\columnwidth}
\centering
\captionof{table}{Risk-screening-scale sweep with a regenerated static plan for each \(\lambda\).}
\label{tab:app-risk-scale}
\footnotesize
\setlength{\tabcolsep}{2.5pt}
\centering
\begin{tabular}{rrrrrrr}\toprule $\lambda$ & $\tau_J$ & Surviving & $T_{\mathrm{plan}}$ & \shortstack{Sam-\\pling} & Speedup & Rel-L2\\\midrule
0.5&0.00861&10/16&0.2844~s&0.2061~s&1.97$\times$&0.01002\\
1.0&0.00944&12/16&0.4798~s&0.1888~s&2.15$\times$&0.01796\\
1.2&0.00977&12/16&0.4991~s&0.1895~s&2.14$\times$&0.01796\\
1.5&0.01027&12/16&0.5221~s&0.1893~s&2.15$\times$&0.01796\\
2.0&0.01109&12/16&0.4837~s&0.1890~s&2.15$\times$&0.01796\\
3.0&0.01275&12/16&0.4944~s&0.1895~s&2.14$\times$&0.01796\\\bottomrule
\end{tabular}
\end{minipage}

For \(\lambda=1.0\)--\(3.0\), \textbf{12/16} candidates survive, with similar latency and Rel-L2. At \(\lambda=0.5\), \textbf{10/16} survive; the more conservative plan has slightly higher latency and lower endpoint error.

\end{document}